\documentclass[12pt,a4paper]{article}
\usepackage[T1]{fontenc}
\usepackage[utf8]{inputenc}
\usepackage{lmodern}
\usepackage[a4paper,margin=25mm]{geometry}
\usepackage{amsmath,amssymb,amsthm,mathtools}
\usepackage{microtype}
\usepackage{graphicx}
\usepackage{booktabs,tabularx,array}
\usepackage{enumitem}
\usepackage{xcolor}
\usepackage{xurl}
\usepackage[unicode,colorlinks=true,linkcolor=blue!45!black,
 citecolor=blue!45!black,urlcolor=blue!45!black,
 pdftitle={On the Arithmetic Complexity of Hypervolume Indicator Computation and Klee’s Measure Problem: Lower Bounds via Reduction from the Permanent},
 pdfauthor={Michael T.M. Emmerich},
 pdfkeywords={Hypervolume Indicator Computation, HVC, Klee Measure Problem, KMP, permanent, arithmetic complexity, CC BY 4.0},
 pdfsubject={Technical Report: Reductions from the permanent to Hypervolume Indicator Computation and the Klee Measure Problem with conditional arithmetic lower bounds}]{hyperref}
\setlist{itemsep=0.25em,topsep=0.4em}
\newtheorem{theorem}{Theorem}[section]
\newtheorem{lemma}[theorem]{Lemma}
\newtheorem{proposition}[theorem]{Proposition}
\newtheorem{corollary}[theorem]{Corollary}
\theoremstyle{definition}

\theoremstyle{remark}

\newcommand{\R}{\mathbb R}
\newcommand{\Q}{\mathbb Q}
\newcommand{\F}{\mathbb F}
\newcommand{\HV}{\operatorname{HV}}
\newcommand{\Mag}{\operatorname{Mag}}
\newcommand{\per}{\operatorname{per}}
\newcommand{\VP}{\mathrm{VP}}
\newcommand{\VNP}{\mathrm{VNP}}

\newcommand{\one}{\mathbf 1}
\newcommand{\conf}{\mathcal C_r}
\newcommand{\matchings}{\mathcal M_r}
\newcommand{\size}{\mathsf L}

\title{On the Arithmetic Complexity of Hypervolume Indicator Computation and Klee’s Measure Problem: Lower Bounds via Reduction from the Permanent}
\author{Michael T.M. Emmerich\thanks{\textcopyright\ 2026 Michael T.M. Emmerich.
Licensed under \href{https://creativecommons.org/licenses/by/4.0/}{CC BY 4.0}.}\\[0.35em]
\normalsize Faculty of Information Technology\\
\normalsize University of Jyv\"askyl\"a}
\date{Technical Report \textperiodcentered\ Revised 8 December 2026}

\begin{document}
\maketitle

\begin{abstract}
The hypervolume indicator is used in multiobjective optimization to
assess solution sets and guide selection in evolutionary algorithms.
Hypervolume Indicator Computation (HVC) asks for the volume of a union
of axis-aligned boxes that share a reference corner. The more general Klee Measure
Problem (KMP) asks for the union volume of arbitrary axis-aligned boxes.
We study the difficulty of solving these problems exactly when both
the number of boxes and the dimension are allowed to grow.

We reduce the computation of the permanent to exact HVC by an
unconditional arithmetic reduction with polynomial overhead. Thus,
polynomial-size arithmetic circuits for the constructed HVC instances
would yield polynomial-size circuits for the permanent. \emph{If
$\VP_{\R}\ne\VNP_{\R}$}, no such circuit family exists. The same
obstruction applies to solving the KMP exactly in the stated
arithmetic model because every anchored instance is also a
KMP instance.
We relate the construction to earlier counting and algebraic results,
give the reverse reduction for rational inputs in the bit model, and
derive exact connections with ordinary $\ell_1$ magnitude. The result
announced by Claude AI (Anthropic) on $\VP\ne\VNP$ remains in preprint
status, and therefore our lower-bound conclusions remain conditional
on its correctness. The reduction and exact identities are unconditional
regardless of the status of that preprint.

It is important to understand two limitations of this result. Firstly,
our lower-bound result concerns growing dimension, corresponding to a
growing number of objectives in multiobjective optimization, but
practical applications often have a fixed number of objectives. The
result, therefore, gives no lower-bound conclusion in that setting.
Secondly, the arithmetic-circuit statement concerns the permanent as
a formal polynomial over $\R$, but it does not establish a lower
bound for computing the permanent of $0$--$1$ matrices in the classical
bit model. It therefore does not resolve the $\mathrm P$ versus
$\mathrm{NP}$ problem.
\end{abstract}

\newpage

\section{Introduction}
\label{sec:models}

\begin{figure}[htbp]
\centering
\includegraphics[width=\linewidth]{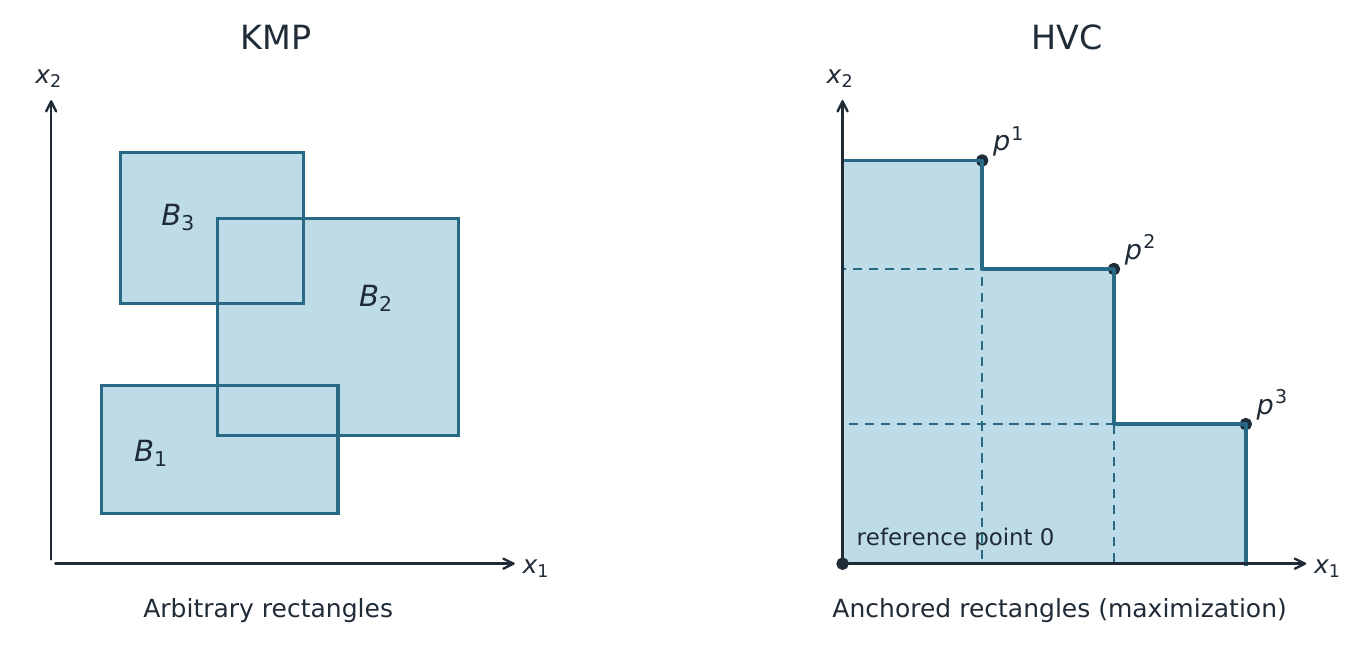}
\caption{The two panels show two-dimensional instances. In the left
panel, the KMP asks for the area of the union of arbitrary axis-aligned
rectangles. In the right panel, HVC for maximization asks for the area
of the union of rectangles joining the
reference point $0$ to the objective vectors $p^1,p^2,p^3$.
The shaded union counts each overlap once.}
\label{fig:boxes}
\end{figure}

In this paper we study lower bounds for two related problems concerning
the volume of a union of axis-aligned boxes. The Klee Measure Problem
(KMP) is a classical problem in computational geometry. It asks for the
volume covered by a finite family of such boxes \cite{Klee1977}.
Hypervolume Indicator Computation (HVC) is the special case in which
all boxes share a reference corner. The volume of their union is the
hypervolume indicator, a performance
measure commonly used in multiobjective optimization to assess Pareto
front approximations \cite{ZitzlerEtAl2003}. The dimension of the boxes
corresponds to the number of objective functions. Note that for maximization, 
each box extends from the reference point to an
objective vector, and the union is the region dominated by at least
one of these vectors. Figure~\ref{fig:boxes} illustrates this geometry.
The indicator is also used to maintain bounded-size archives of
non-dominated solutions \cite{KnowlesCorneFleischer2003} and to guide
selection in multiobjective optimization algorithms such as SMS-EMOA
\cite{BeumeNaujoksEmmerich2007}. These applications motivate the study
of exact computation.

We ask whether exact HVC and KMP can be computed using a number of
arithmetic operations that is polynomial in both the number of input
boxes and the dimension. For HVC, these parameters are the number of
objective vectors and the number of objectives, respectively.

Exact algorithms and lower bounds for KMP and HVC have been studied
in several computational models. We review these results in the
\hyperref[sec:related]{related-work section}, distinguishing the
fixed-dimensional setting from the case where the dimension grows.
This distinction is important because polynomial running time for
every fixed dimension need not give a polynomial bound in both
the number of boxes and the dimension.

To address this question, we study the \textit{arithmetic circuit
complexity} of the computation. We count the gates used to compute a
polynomial by addition and multiplication, with field constants
available and intermediate results reusable. The precise gate-counting
convention is given below. Establishing a lower bound on circuit size
requires an argument beyond counting hardness alone.

\begin{center}
\fbox{%
  \begin{minipage}{0.92\linewidth}
    Our main result is an \textbf{unconditional arithmetic reduction}
    from the permanent of a square matrix to HVC with
    \textbf{polynomial overhead}. Since HVC is the special case of KMP
    in which all boxes share a common reference corner, the same
    reduction applies to KMP with the same overhead. Thus, a
    polynomial-size arithmetic circuit family for either problem would
    yield one for the permanent, and the resulting circuit lower bounds
    apply to both HVC and KMP.
  \end{minipage}%
}
\end{center}

The connection with the permanent is also suggested by ordinary
$\ell_1$ magnitude of dominated sets, which is closely related to the
hypervolume indicator \cite{Emmerich2026Magnitude}. We first give a
direct geometric construction for HVC, so no familiarity with magnitude
is needed for the main reduction. We then explain the connection with
magnitude and derive a corresponding arithmetic reduction.
Importantly, our result transfers arithmetic
circuit lower bounds for the permanent to the constructed hypervolume
family. In particular, if $\VP_{\R}\ne\VNP_{\R}$, this family has no
polynomial-size arithmetic circuits. The same obstruction applies to
the exact computation of the KMP because every HVC instance is also a
KMP instance.

The geometric idea of the reduction is as follows. We place anchored boxes inside an enclosing box so that the uncovered
region represents matchings in a bipartite graph. A parameter $t$
records the size of each matching. The uncovered volume
is a polynomial in $t$, and its coefficient of highest possible degree
is the permanent.
The coefficient of $t^r$ is the factor multiplying $t^r$ in the
expanded polynomial. For example, for
$A=\begin{pmatrix}2&3\\4&5\end{pmatrix}$, we have
\[
  Q_2(A,t)=1+14t+22t^2.
\]
The coefficient of $t^2$ is $22$, which is exactly the permanent
$\operatorname{per}(A)=2\cdot 5+3\cdot 4$.
To compute the permanent of a given $r\times r$ matrix via HVC, we
use $r^2(r-1)$ boxes in $r^2$ dimensions and recover the permanent
by interpolation from $r+1$ HVC evaluations. Our construction is based
on the row--column conflict graph used by Briquel and
Koiran~\cite{BriquelKoiran2009} to express the partial permanent as an
independent-set polynomial. We realize this polynomial as the uncovered
volume using boxes whose lower corners are the origin and whose upper
corners have positive coordinates.

We also give a reduction in the opposite direction, from HVC to the
permanent. Given anchored boxes with rational coordinates, we compute
their exact union volume using an oracle that returns the permanent of
a square matrix. Both the number of oracle calls and the number of bit
operations needed to construct the queries and recover the volume are
polynomial in the total binary encoding length of the input. We also
derive corresponding identities for ordinary $\ell_1$ magnitude. The
proofs are self-contained apart from the cited counting and algebraic
completeness theorems.

\subsection{Definitions and computational models}

We now specify the inputs and the three measures of complexity used
in the reductions.

For maximization, let $\lambda_d$ denote Lebesgue measure in dimension
$d$. Let $P=\{p^1,\ldots,p^n\}\subseteq\R_{\ge0}^d$ be the set of
objective vectors, and use the reference point $0=(0,\ldots,0)$. Write
\begin{equation}
 [0,p]=\prod_{i=1}^d[0,p_i],\qquad
 D(P)=\bigcup_{p\in P}[0,p],\qquad
 \HV_d(P)=\lambda_d(D(P)).
 \label{eq:hv}
\end{equation}
Thus $D(P)$ contains the points (Pareto) dominated by \emph{at least one} input
vector. It is downward closed, which means that $0\le x\le y\in D(P)$
implies $x\in D(P)$.
The KMP permits arbitrary axis-aligned boxes
$\prod_i[\ell_i,u_i]$. HVC is its anchored special case and returns
the value $\HV_d(P)$ defined in \eqref{eq:hv}.

We distinguish three measures of complexity.
\begin{enumerate}
 \item \textbf{Bit complexity.} Coordinates are integers or rationals
 encoded in binary. Running time includes operations on their bits.
 The class $\#\mathrm P$ consists of integer-valued functions that count
 accepting paths of polynomial-time nondeterministic computations.
 \item \textbf{Arithmetic circuit complexity.} A circuit uses variables,
 field constants, addition and multiplication. Negative constants permit
 subtraction. Intermediate results may be reused. The size $\size(f)$ is
 the minimum number of gates computing the \emph{formal polynomial} $f$.
 We also count variable and constant gates. Our reductions are over
 $\Q$ or $\R$. The conditional circuit lower bounds are stated over $\R$.
 \item \textbf{Representation size.} A symbolic algorithm may store
 $S$ objects called primitives. This is a complexity bound only after the
 cost of constructing and evaluating each object is specified.
\end{enumerate}

Over a fixed field, such as $\R$, a polynomial family belongs to
$\VP$ if its number
of variables, total degree, and arithmetic circuit size are polynomially
bounded in its index. A family $(f_n)$ belongs to $\VNP$ if there exist
a family $(h_n)$ in $\VP$ and a polynomially bounded function $p$ such
that $f_n(x)=\sum_{w\in\{0,1\}^{p(n)}} h_n(x,w)$. Over fields of
characteristic different from two, Valiant proved that the permanent
family is $\VNP$-complete under polynomially bounded
projections~\cite[Theorem~2]{ValiantAlgebra}. A projection obtains one
polynomial from another by replacing each variable with an input
variable or a field constant. Our reduction is an \emph{arithmetic
oracle reduction}, also called a \emph{c-reduction}. A family $(f_n)$
c-reduces to a family $(g_m)$ if, for some polynomially bounded function
$t$, each $f_n$ can be computed by an arithmetic circuit of size
polynomial in $n$ that may use oracle gates for $g_{t(n)}$. Each oracle
gate counts as one operation. It evaluates $g_{t(n)}$ on inputs supplied
by the circuit, and later gates may reuse its output.

\textbf{The remainder of the paper is organized as follows:}
The following \hyperref[sec:related]{related-work section} places our
arithmetic reduction beside classical, fine-grained, parameterized,
and counting-complexity results for KMP and HVC.
In Section~\ref{sec:binary}, we distinguish the integer permanent of a
zero--one matrix, the permanent in characteristic two, and the formal
permanent polynomial over $\R$.
We then review Bringmann and Friedrich's proof that exact HVC is
$\#\mathrm{P}$-hard even for anchored boxes with upper corners in
$\{1,2\}^d$ (Section~\ref{sec:bf}).
Section~\ref{sec:directions} gives the bit-model reduction from rational
KMP to the integer permanent and introduces Briquel and Koiran's
partial-permanent formulation for the reverse direction.
In Section~\ref{sec:construction}, we construct anchored boxes whose
uncovered volume in an enclosing box equals the weighted sum over
matchings.
Interpolation then recovers the permanent of an $r\times r$ matrix
from $r+1$ HVC evaluations, transferring arithmetic circuit lower
bounds from the permanent to HVC and KMP (Section~\ref{sec:transfer}).

For ordinary $\ell_1$ magnitude, we give a formula requiring one HVC
evaluation and a direct reduction from the permanent to magnitude
(Section~\ref{sec:magnitude}).
In Section~\ref{sec:primitives}, we relate the number of primitives in
an exact symbolic representation to the cost of constructing and
evaluating them.
Section~\ref{sec:limits} reviews exact algorithms in fixed dimension
and explains why the reduction does not preserve relative-error
approximation guarantees.
We conclude by deriving a quantitative lower bound under the announced
permanent bound and discussing its scope for optimization with a fixed
number of objectives (Section~\ref{sec:discussion}).

The appendices begin with a finite-difference proof of the
coefficient-extraction formula (Appendix~\ref{app:interpolation}).
We then show how to remove coordinate ties while preserving the exact
reduction (Appendix~\ref{app:general-position}).
Appendix~\ref{app:vnp} proves that the constructed hypervolume
polynomial family is $\VNP$-complete under c-reductions in
characteristic zero.
A direct derivation of the magnitude formula from the $\ell_1$
similarity kernel follows in Appendix~\ref{app:magnitude}.
Finally, Appendix~\ref{app:branches} shows how to convert a
bounded-time arithmetic comparison algorithm for a polynomial into
an arithmetic circuit, including when the algorithm uses division.

\section*{Related work}
\label{sec:related}

We now place the arithmetic reduction beside earlier results for KMP
and HVC. The purpose of this comparison is to identify which aspects
of exact computation are already understood and which question the
present paper addresses. Throughout this section, $n$ denotes the
number of boxes, or equivalently the number of input points for HVC,
and $d$ denotes the dimension. In a bound with subscript $d$, the
hidden constant may depend on $d$. The notation $\widetilde O_d$
also suppresses factors polylogarithmic in $n$.

\subsection*{Classical bounds and exact algorithms for KMP}

Klee's original question concerns the length of a union of intervals
\cite{Klee1977}. Fredman and Weide proved an unconditional
$\Omega(n\log n)$ lower bound even when comparisons between arbitrary
linear functions of the endpoints are permitted
\cite{FredmanWeide1978}. This is a linear decision-tree result.
It should be distinguished from the bounded-degree algebraic
decision-tree result for HVC discussed below. The interval lower bound
extends to KMP in every fixed dimension: replace each interval $I_i$
by $I_i\times[0,1]^{d-1}$. The union volume then equals the original
union length.

The algorithmic history also begins with the low-dimensional case.
Bentley's plane sweep computes the area of a union of rectangles in
$O(n\log n)$ time by maintaining covered interval length along the
sweep line. For higher dimensions, Overmars and Yap obtained
$O_d(n^{d/2}\log n)$ time \cite{OvermarsYap1991}. Chan first reduced
the logarithmic overhead and subsequently obtained
$O_d(n^{d/2})$ time for every fixed $d\ge3$
\cite{Chan2010,Chan2013}. These are running-time upper bounds in the
geometric model, where coordinate arithmetic and comparisons have
unit cost. For binary-encoded rational coordinates, the cost of the
number operations must additionally be accounted for. The dependence
on $d$ hidden in these fixed-dimensional bounds is not a uniform
polynomial bound in both $n$ and $d$.

\subsection*{Exact HVC in fixed dimension}

Anchoring the boxes changes the low-dimensional problem substantially.
In dimension one, their union length is obtained by finding the largest
coordinate, which takes $\Theta(n)$ time for unsorted input. Thus the
interval-union reduction used above does not establish an HVC lower
bound. Beume et al. instead reduce \textsc{UniformGap} to HVC and
prove an unconditional $\Omega(n\log n)$ lower bound for each fixed
$d\ge2$ in the bounded-degree algebraic decision-tree model
\cite[Theorem~1]{BeumeEtAl2009}. Their construction already uses
mutually non-dominated points. The same paper gives a matching
$O(n\log n)$ algorithm in dimension three
\cite[Theorem~2]{BeumeEtAl2009}.

For higher fixed dimensions, Chan's algorithm for orthants gives
$\widetilde O_d(n^{d/3})$ time for HVC \cite{Chan2013}.
Table~\ref{tab:hvc-bounds} records the distinction from general KMP.
In particular, the tight $n^{3/2-o(1)}$ conditional bound for
three-dimensional KMP, discussed below, cannot hold for
three-dimensional HVC, which has an $O(n\log n)$ algorithm.

\begin{table}[htbp]
\centering
\small
\begin{tabular}{@{}clll@{}}
\toprule
Dimension & HVC lower bound & HVC upper bound & Bounds match? \\
\midrule
$1$ & $\Omega(n)$ & $O(n)$ & Yes \\
$2,3$ & $\Omega(n\log n)$ & $O(n\log n)$ & Yes \\
$4$ & $\Omega(n\log n)$ & $\widetilde O(n^{4/3})$ & Open \\
$5$ & $\Omega(n\log n)$ & $\widetilde O(n^{5/3})$ & Open \\
Fixed $d\ge4$ & $\Omega(n\log n)$ & $\widetilde O_d(n^{d/3})$ & Open \\
\bottomrule
\end{tabular}
\caption{Unconditional lower bounds and exact algorithmic upper
bounds for HVC. The lower bounds for $d\ge2$ are in the bounded-degree
algebraic decision-tree model \cite{BeumeEtAl2009}. The higher-dimensional
upper bounds are due to Chan \cite{Chan2013}. The last column compares
these unconditional bounds. It makes no claim that conditional bounds
for HVC are absent.}
\label{tab:hvc-bounds}
\end{table}

There is also a substantial literature on algorithms intended for
repeated HVC calls within multiobjective optimization. Fonseca, Paquete,
and L\'opez-Ib\'a\~nez developed a recursive dimension sweep with
$O_d(n^{d-2}\log n)$ time for $d>2$
\cite{FonsecaPaqueteLopez2006}. Guerreiro, Fonseca, and Emmerich gave
a dedicated four-dimensional sweep with $O(n^2)$ time
\cite{GuerreiroFonsecaEmmerich2012}. The WFG algorithm computes
exclusive contributions by recursively subtracting the hypervolume
of coordinatewise bounded point sets \cite{WhileBradstreetBarone2012}.
Lacour, Klamroth, and Fonseca instead partition the dominated region
into disjoint boxes and sum their volumes
\cite{LacourKlamrothFonseca2017}. These approaches address the cost
of concrete algorithms. Their empirical performance and
algorithm-specific worst cases should be distinguished from lower
bounds applying to every algorithm in a specified model. Guerreiro,
Fonseca, and Paquete survey these methods and distinguish total HVC
from computing contributions, updating the indicator, and selecting a
subset of prescribed size \cite{GuerreiroFonsecaPaquete2022}.
The problem studied here is total HVC.

\subsection*{Fine-grained lower bounds for KMP}

Conditional running-time bounds give more information about the
exponent for fixed $d$. Chan reduces detection of a $d$-clique in an
$N$-vertex graph to KMP in dimension $d$ with $O_d(N^2)$ boxes
\cite[Observation~5.2]{Chan2010}. For every missing edge, boxes cover
the coordinate choices containing that edge. The enclosing box is
fully covered precisely when no $d$-clique exists. Consequently, an
$O_d(n^{d/2-\varepsilon})$ combinatorial KMP algorithm would give an
$O_d(N^2+N^{d-2\varepsilon})$ combinatorial clique algorithm.
For each fixed $d\ge3$, this contradicts the Combinatorial Clique
Hypothesis, which excludes $O(N^{d-\delta})$ combinatorial algorithms
for every fixed $\delta>0$. Here ``combinatorial'' excludes the
algebraic techniques used in fast matrix multiplication, as in the
cited hypothesis. This conditional obstruction does not rule out
improvements that use such techniques.

K\"unnemann removed that restriction for KMP in dimension three
\cite[Theorem~V.1]{Kunnemann2022}. Under the 3-uniform hyperclique
\emph{counting} hypothesis, there is no
$O(n^{3/2-\varepsilon})$ algorithm for any fixed $\varepsilon>0$.
This matches the exponent of Chan's upper bound. The counting
hypothesis states that, for every fixed $k\ge4$, counting
$k$-cliques in a 3-uniform hypergraph on $N$ vertices admits no
$O(N^{k-\delta})$ algorithm for any fixed $\delta>0$.
The corresponding detection hypothesis implies this counting
hypothesis, since an exact count decides existence. The converse
implication is not assumed. These hypotheses concern uniform
running-time algorithms, rather than sizes of nonuniform arithmetic
circuits. An exclusion of randomized algorithms requires the
corresponding randomized version of the hypothesis.

Gorbachev and K\"unnemann developed the approach further through
\emph{prefix covering designs}
\cite[Proposition~2 and Theorem~8]{GorbachevKunnemann2023}.
A design with parameters $(d,K,a)$ organizes vertex choices into
coordinate prefixes so that consistency and missing hyperedges can
be represented using $O(N^a)$ boxes in dimension $d$.
The resulting exponent is $K/a$. The counting interpretation of the
uncovered volume gives the KMP bounds already under the counting
hypothesis. Their coverage and depth bounds are stated under the
detection hypothesis. Table~\ref{tab:kmp-exponents} lists the
resulting KMP exponents in small dimensions. More generally, the
construction yields exponents
\[
 \alpha_d=\frac d3+\frac{2\sqrt d}{9}-o(\sqrt d)
 \qquad(d\to\infty).
\]
For each fixed $d$, the corresponding conclusion excludes
$O_d(n^{\alpha_d-\varepsilon})$ time for every fixed
$\varepsilon>0$ under the stated hypothesis. The term $o(\sqrt d)$
describes the dependence of these exponents on $d$, rather than a
limit in $n$. A gap to the general upper-bound exponent $d/2$
remains for $d\ge4$.

\begin{table}[htbp]
\centering
\small
\begin{tabular}{@{}crrc@{}}
\toprule
$d$ & Lower-bound exponent $\alpha_d$ & Decimal value & Upper exponent $d/2$ \\
\midrule
3 & $3/2$ & $1.50000$ & $1.5$ \\
4 & $40/21$ & $1.90476\ldots$ & $2$ \\
5 & $20/9$ & $2.22222\ldots$ & $2.5$ \\
6 & $18/7$ & $2.57142\ldots$ & $3$ \\
7 & $3$ & $3.00000$ & $3.5$ \\
8 & $10/3$ & $3.33333\ldots$ & $4$ \\
9 & $81/22$ & $3.68181\ldots$ & $4.5$ \\
10 & $150/37$ & $4.05405\ldots$ & $5$ \\
\bottomrule
\end{tabular}
\caption{Conditional running-time exponents for general KMP.
Each row excludes $O(n^{\alpha_d-\varepsilon})$ time for every
fixed $\varepsilon>0$ under the 3-uniform hyperclique counting
hypothesis, and hence also under its detection version. The
three-dimensional bound is due to K\"unnemann \cite{Kunnemann2022}.
The other values are from Gorbachev and K\"unnemann's Table~1,
with exact fractions obtained from their Theorems~5 and~7 and the
covering-design parameters in the full version
\cite{GorbachevKunnemann2023}. These are KMP bounds, not HVC bounds
in the same dimension.}
\label{tab:kmp-exponents}
\end{table}

\subsection*{Dimension as a parameter and transfer to HVC}

The inclusion of HVC in KMP transfers upper bounds to HVC and lower
bounds from HVC to KMP. Transferring a KMP lower bound in the opposite
direction requires an additional reduction. Bringmann supplies such
a reduction by replacing a $d$-dimensional KMP instance with HVC
instances in dimension $2d$ \cite[Theorem~3]{Bringmann2013}.
The construction uses $2^d$ HVC evaluations on $O_d(n)$ boxes,
together with coordinate sorting and additional arithmetic.
For fixed $d$, this is a constant number of calls.
Importantly, both the dimension increase and the factors depending
only on $d$ must be retained when comparing bounds.

For example, combining this reduction with the KMP exponent
$\alpha_d$ above rules out $O(n^{\alpha_d-\varepsilon})$ HVC
algorithms in dimension $2d$, under the same hyperclique hypothesis.
The reduction overhead is $O_d(n\log n)$ and does not erase this
consequence. Thus the three-dimensional KMP bound gives an exponent
$3/2$ obstruction for \emph{six}-dimensional HVC.
It gives no such obstruction in three dimensions. Appending
coordinates of length one extends this conclusion to larger target
dimensions.

Chan's clique reduction and Bringmann's dimension-doubling reduction
also establish W[1]-hardness with dimension as parameter.
Consequently, an exact algorithm with running time
$f(d)L^{O(1)}$, where $L$ is the total binary input length, would
imply $\mathrm{FPT}=\mathrm{W[1]}$. A sharper statement follows
from the ETH lower bound for Clique
\cite[Theorem~5.1]{LokshtanovMarxSaurabh2011} and the same reductions
\cite[Corollary~2]{Bringmann2013}: under ETH, there is no exact
algorithm taking $f(d)n^{g(d)}$ time with $g(d)=o(d)$, for any
computable function $f$.
This statement applies already to the short-coordinate instances of
the reductions. Any fixed polynomial cost in coordinate bit length
can be absorbed into the parameter factor and the exponent.
To see why the parameter factor is permitted, a hypothetical HVC
algorithm would give a $k$-Clique algorithm with time
$f'(k)N^{2g(2k)+O(1)}=f'(k)N^{o(k)}$.
The $2^k$ calls of Bringmann's reduction are absorbed into $f'(k)$.
The conclusion does not identify the optimal linear coefficient of
$d$ in the exponent, and in particular does not establish optimality
of Chan's exponent $d/3$.

Worst-case hardness also permits favorable input distributions.
Bringmann and Friedrich study independent, uniformly distributed
points on the standard simplex and obtain an exact HVC algorithm
with expected running time
$O(d^{d^2/2}n+dn^2)$ for $d\ge3$
\cite[Theorem~2]{BringmannFriedrich2013}.
This is fixed-parameter tractability in their specified average-case
model. It does not assert an average-case bound for arbitrary Pareto
fronts or contradict the worst-case statements.

\subsection*{Counting complexity and approximation}

For growing dimension, Bringmann and Friedrich established
$\#\mathrm P$-hardness of exact union-volume computation even for
anchored boxes with upper corners in $\{1,2\}^d$
\cite[Theorem~1]{BringmannFriedrich}.
Section~\ref{sec:bf} recalls this reduction. For integer endpoints,
the union volume counts covered unit cells and belongs to
$\#\mathrm P$. For rational endpoints, scaling gives an exact
counting problem with a known denominator, as explained in
Section~\ref{sec:directions}. Polynomial-time exact computation in
the total binary input length would therefore imply
$\mathrm{FP}=\#\mathrm P$, and in particular $\mathrm P=\mathrm{NP}$.

Approximation asks a different question. The union-volume scheme
of Bringmann and Friedrich gives $O(nd\varepsilon^{-2})$ time for
boxes at constant success probability in its arithmetic and sampling
model \cite{BringmannFriedrich}. For fixed $d$, Bringmann et al.
improve this to
$O_d((n+\varepsilon^{-2})\log^{2d+1}n)$ time using explicit corner
coordinates \cite[Theorem~2]{BringmannEtAl2025}. Their matching
$\Omega(n/\varepsilon^2)$ query lower bound concerns general objects
accessed only through volume, uniform-sampling, and membership
oracles \cite[Theorem~1]{BringmannEtAl2025}. It is not a lower bound
for boxes with accessible corner coordinates, nor is it an exact
arithmetic-circuit lower bound. We return to the effect of
approximation on our reduction in Section~\ref{sec:limits}.

\subsection*{Position of the permanent reduction}

The preceding results measure different computational resources.
Decision-tree bounds count tests on real inputs. Clique and
hyperclique reductions constrain fixed-dimensional running times.
Parameterized bounds constrain the dependence on growing dimension.
Counting hardness concerns exact finite encodings in the bit model.
Our question concerns the size of arithmetic circuits computing a
formal polynomial over $\R$, with field constants and reuse of
intermediate results.

The algebraic starting point is Briquel and Koiran's representation
of the partial permanent as an independent-set polynomial of the
row--column conflict graph \cite[Theorem~5]{BriquelKoiran2009}.
We realize that polynomial as the uncovered volume of a family of
anchored boxes. The construction therefore applies directly to HVC.
It does not first establish hardness for unrestricted boxes and then
invoke dimension doubling. With $d=r^2$ and $n=r^2(r-1)$, the
reduction gives
\[
 \size(\per_r)\le(r+1)\size(H_r)+O(r^3),
\]
as proved in Theorem~\ref{thm:transfer}. The formal polynomial family
$(H_r)$ agrees with the geometric hypervolume on the positive inputs
of the construction. All its input parameters are polynomially
related to $r$. Under $\VP_{\R}\ne\VNP_{\R}$, it consequently has
no polynomial-size arithmetic circuit family. The obstruction then
extends to KMP by inclusion.

Importantly, earlier $\#\mathrm P$-hardness does not by itself prove
this circuit statement. A bit-model reduction and a lower-bound
assumption about Boolean computation do not supply a lower bound
for formal polynomials with arbitrary real constants. The arithmetic
reduction above supplies the required connection to the permanent.
For the same reason, our conclusion does not supersede the
fine-grained or ETH-based bounds. It concerns growing dimension,
gives no stronger fixed-dimensional exponent, and supplies no
explicit exponential circuit lower bound from
$\VP_{\R}\ne\VNP_{\R}$ alone. It does not resolve
$\mathrm P$ versus $\mathrm{NP}$.

\section{The permanent and the underlying field}
\label{sec:binary}

We begin with a distinction that will be used throughout the argument.
The permanent has the same defining expression over different fields,
but its computational properties depend on the arithmetic in which it
is evaluated. In particular, a matrix whose entries are zero or one
need not be a matrix evaluated over the two-element field.

The permanent of an $r\times r$ matrix is
\begin{equation}
 \per_r(A)=\sum_{\sigma\in S_r}\prod_{i=1}^r a_{i,\sigma(i)}.
 \label{eq:permanent}
\end{equation}
The determinant inserts the sign of $\sigma$ in each summand. The input
alphabet and the arithmetic used to evaluate these expressions are
separate choices.

\paragraph{A zero--one matrix evaluated over the integers.}
If $a_{ij}\in\{0,1\}$, then $\per(A)$ counts perfect matchings in the
corresponding bipartite graph. This integer-valued problem is
$\#\mathrm P$-complete \cite{ValiantCounting}. Restricting the entries
to zero and one does not make the integer permanent equal to the
determinant. For example,
\begin{equation}
 A=\begin{pmatrix}1&1\\1&1\end{pmatrix}
 \quad\Longrightarrow\quad \per(A)=2,\qquad\det(A)=0.
 \label{eq:binary-example}
\end{equation}

\paragraph{A matrix evaluated in characteristic two.}
Here $-1=1$, so the signs disappear and
$\per(A)=\det(A)$. Over $\F_2$ this computes the \emph{parity} of the
matching count. Both answers in \eqref{eq:binary-example} reduce to zero.
Valiant explicitly distinguishes this case \cite[Theorem 3]{ValiantCounting}.
Our arithmetic lower-bound conclusions are over $\R$, which has
characteristic zero.

\paragraph{A formal polynomial over the reals.}
For circuit lower bounds the $a_{ij}$ are independent indeterminates.
The circuit must compute \eqref{eq:permanent} as a polynomial identity.
Agreement only on zero--one inputs is weaker. For example, $x^2$ and $x$ agree on
$\{0,1\}$ but are distinct polynomials. Converting an arbitrary circuit
correct on the Boolean cube into a circuit for its multilinear extension
requires a separate complexity argument. A lower bound for the formal
polynomial therefore does not by itself give a lower bound for every
algorithm whose inputs are restricted to zero--one matrices. This
input restriction and the choice of characteristic are separate issues.

For our transfer, it suffices that an arithmetic circuit is correct for
all positive real parameters. This is because two real polynomials
that agree on a nonempty open set are identical. Positivity therefore causes no loss in
the formal-polynomial reduction.

\section{Counting complexity of HVC}
\label{sec:bf}

Next we recall how a volume can encode a count. The construction below
is useful background for the weighted construction later in the paper:
each small cell represents a choice, and a box covers the cells that
violate a prescribed condition. Here all relevant cells have unit
volume, so the resulting volume is an integer count.

Bringmann and Friedrich prove $\#\mathrm P$ hardness using boxes anchored
at the origin with upper corners in $\{1,2\}^d$
\cite[Theorem 1]{BringmannFriedrich}. This is already a hardness proof for
HVC when $d$ is part of the input.

The reduction has the following form. For a monotone CNF
$F(x)=\bigwedge_C\bigvee_{i\in C}x_i$, introduce a corner
\[
 p^C_i=\begin{cases}1,&i\in C,\\2,&i\notin C.\end{cases}
\]
Partition $[0,2]^d$, ignoring boundaries of zero volume, into the unit
cells indexed by $x\in\{0,1\}^d$. The cell for $x$ is covered by
$[0,p^C]$ precisely when every variable in $C$ is zero, so that clause
is violated. It follows that
\begin{equation}
 \HV_d(\{p^C\})=2^d-\#\{x:F(x)=1\}.
 \label{eq:bf}
\end{equation}
All counts here are integers, and we do not reduce them modulo two.

For this restricted family, membership in $\#\mathrm P$ follows by
guessing $x$ and testing whether its cell is covered. Together with the
hardness theorem, this gives completeness under polynomial-time
counting oracle reductions. The subtraction in \eqref{eq:bf} is part
of the reduction, so it does not give a parsimonious equality with the satisfying
assignment count. A polynomial-time exact bit algorithm would therefore
imply $\mathrm{FP}=\#\mathrm P$, and hence $\mathrm P=\mathrm{NP}$.
This does not supply an unconditional exponential running-time bound.
The rational-valued output function of HVC should not itself be called a
$\#\mathrm P$ function without specifying an integer scaling convention.

\begin{table}[htbp]
\centering
\caption{Two different transfers of hardness. Both allow growing dimension.}
\label{tab:comparison}
\renewcommand{\arraystretch}{1.16}
\begin{tabularx}{\linewidth}{@{}p{0.21\linewidth}XX@{}}
\toprule
 & Counting reduction & Arithmetic reduction below\\
\midrule
Source & Number of satisfying Boolean assignments & Generic permanent polynomial\\
Coordinates & Fixed values $1$ and $2$ & Positive expressions $ta_e$ and $1+ta_e$\\
Arithmetic & Exact integer counts, encoded in bits & Formal polynomial identities over $\R$\\
Consequence & $\#\mathrm P$ hardness & Permanent circuit lower bounds transfer\\
Extra premise for an impossibility result & E.g.\ $\mathrm{FP}\ne\#\mathrm P$ & A permanent circuit lower bound\\
\bottomrule
\end{tabularx}
\end{table}

The two results complement one another. A counting reduction alone does
not establish an arithmetic circuit lower bound. Conversely, a formal
arithmetic lower bound alone does not settle the complexity of arbitrary
bit algorithms.

\section{Reductions and related algebraic constructions}
\label{sec:directions}

We now consider the relation with the permanent more closely. There
are two questions to distinguish. Can a permanent oracle be used to
solve the KMP? Conversely, can a volume oracle be used to compute
the permanent? Both directions are meaningful, but it is the second
that transfers a permanent lower bound to volume computation. We first
explain the bit-model relation, then identify the algebraic construction
needed for the arithmetic argument.

\subsection{The KMP reduces to the permanent in the bit model}

For binary-encoded rational endpoints, the KMP can be solved exactly
using polynomially many calls to an integer permanent oracle. This is a
consequence of Valiant's counting completeness theorem
\cite[Theorem 1]{ValiantCounting}. To apply that theorem, we first
show that the scaled union volume is a $\#\mathrm P$ function.

For each axis $i$, multiply all endpoints by the product $q_i$ of their
positive denominators, then translate so that all endpoints are
nonnegative integers. The resulting boxes lie in an integer bounding
box $\prod_i[0,B_i]$. Their union is, up to boundaries of zero measure,
a union of unit cells indexed by integer vectors
$z\in\prod_i\{0,\ldots,B_i-1\}$. A cell is covered precisely when
its index satisfies $\ell_i\le z_i<u_i$ on every axis for at least one
scaled input box.

The nondeterministic computation guesses the binary encoding of $z$
and accepts precisely when this test succeeds. Thus there is one
accepting witness for each covered cell, even if that cell belongs to
several boxes. The guessed
vector has polynomially many bits, and the test takes polynomial time.
The denominator products and scaled endpoints also have polynomial
bit length. Empty input and zero-volume bounding boxes return zero
directly. Thus the scaled union volume is a $\#\mathrm P$ function.
An oracle reduction to the zero--one permanent computes this integer.
We then divide it by $\prod_i q_i$ to recover the original rational volume.

This establishes a polynomial-time Turing reduction from the KMP with
rational endpoints to the problem of computing the integer permanent.
This bit-model reduction uses counting completeness. A global
arithmetic-circuit representation for arbitrary real box coordinates
requires a different argument.

\subsection{The opposite direction and its role in lower bounds}

The counting hardness in Section~\ref{sec:bf} already implies a
polynomial-time counting-oracle reduction in the other direction,
from the zero--one permanent to HVC, the anchored special case of the KMP.
This does not by itself transfer lower bounds for \emph{formal polynomials}.
For that purpose, Section~\ref{sec:construction} realizes a weighted
polynomial on a positive open domain and Section~\ref{sec:transfer}
uses arithmetic interpolation. More precisely, the two steps are
\[
 \begin{aligned}
 \text{permanent polynomial}&\ \le_c\ H_r,\\
 \{\text{constructed anchored inputs}\}&\ \subseteq\
 \{\text{KMP inputs}\}.
 \end{aligned}
\]
Here the last symbol denotes an inclusion of geometric instances,
not an assertion that the volume function for unrestricted KMP inputs
is a single polynomial.

\subsection{A geometrical realization of the  partial permanent}

We next describe the algebraic construction of Briquel and Koiran
\cite{BriquelKoiran2009}. It provides the conflict graph and polynomial
that we will realize geometrically.

For an $r\times r$ matrix $A=(a_{ij})$, let $G_r$ be the graph with one
vertex for each matrix position and an edge between two distinct
positions whenever they share a row or a column. An independent set
in $G_r$ is thus a selection of matrix entries with at most one entry
in each row and at most one in each column. Briquel and
Koiran~\cite[Section~3, Theorems~3 and~5]{BriquelKoiran2009}
identify the weighted independent-set polynomial of $G_r$ with the
partial permanent and establish that this family is $\VNP$-complete
under polynomially bounded projections over fields of characteristic
different from two.

We assign the weight $t a_{ij}$ to the vertex $(i,j)$. With this
substitution, their polynomial is exactly our residual polynomial
\[
  Q_r(A,t)
  = \sum_{\substack{S\subseteq V(G_r)\\ S\text{ independent}}}
      t^{|S|}\prod_{(i,j)\in S} a_{ij}.
\]
The exponent of $t$ records the number of selected entries. In
particular, an independent set of size $r$ uses every row and every
column exactly once and therefore corresponds to a permutation.
Consequently,
\[
  [t^r]Q_r(A,t)
  = \sum_{\sigma\in S_r}\prod_{i=1}^r a_{i,\sigma(i)}
  = \operatorname{per}(A).
\]

The geometric step is to realize the entire polynomial $Q_r(A,t)$
as an uncovered volume. Let $D(A,t)$ denote the ambient box and let
$\mathcal{B}(A,t)$ denote the family of anchored boxes with positive
upper corners specified in~\eqref{eq:corners}. For this construction, we prove the identity
\[
  Q_r(A,t)
  = \operatorname{vol}\bigl(D(A,t)\bigr)
    - \operatorname{vol}\!\left(\bigcup_{B\in\mathcal{B}(A,t)} B\right).
\]
Since $Q_r(A,t)$ has degree at most $r$ in $t$, evaluating the union
volume at $r+1$ distinct admissible values of $t$ and subtracting each
result from the corresponding ambient volume gives enough values to
recover $\operatorname{per}(A)$ by interpolation.

The remaining task is therefore geometric. In the following section,
we construct an explicit family of boxes and prove that the volume
they leave uncovered equals the weighted independent-set polynomial.
\section{Encoding matchings by a hypervolume residual}
\label{sec:construction}

The task is now geometric: how can a union of anchored boxes distinguish
a matching from an arbitrary selection of matrix entries? We will use
one coordinate for each permitted entry. A choice between two intervals
on that axis records whether the entry is selected. The boxes will
cover selections containing a conflict, leaving the matchings in the
complement inside an enclosing box. We first examine this mechanism
in three dimensions, where it can be drawn explicitly.

\subsection{A three-dimensional example}
\label{sec:3d-example}

A sparse matrix keeps the construction three-dimensional and makes
the conflict boxes visible.
Consider the matrix
\[
 A=\begin{pmatrix}a&b\\c&0\end{pmatrix},\qquad a,b,c>0.
\]
We omit the position whose entry is fixed at zero. There are therefore
three permitted positions, represented by the coordinates
$(x_a,x_b,x_c)$. Selecting both $a$ and $b$ creates a conflict in the
first row. Similarly, selecting both $a$ and $c$ creates a conflict in
the first column. The entries $b$ and $c$ are compatible, since they lie in
different rows and different columns. This sparse example has three
coordinates, but a general $2\times2$ matrix will require four.

For the first picture, set $a=b=c=1$ and take the enclosing cube
$C=[0,2]^3$. Split each axis at $1$. A coordinate in $[0,1]$ means
that its entry is selected, and a coordinate in $(1,2]$ means that
it is not selected. Thus the eight unit cells of $C$ represent the
eight subsets of $\{a,b,c\}$. Here these letters label matrix positions
as well as their weights. Shared cell boundaries have zero volume and
do not affect any of the calculations.

To cover the selections containing a conflicting pair, introduce
\begin{equation}
 \begin{aligned}
 B_{ab}&=[0,1]\times[0,1]\times[0,2],\\
 B_{ac}&=[0,1]\times[0,2]\times[0,1].
 \end{aligned}
 \label{eq:3d-boxes}
\end{equation}
The box $B_{ab}$ requires $a$ and $b$ to be selected and leaves the
choice of $c$ unrestricted. It therefore covers the two cells for
$\{a,b\}$ and $\{a,b,c\}$. Similarly, $B_{ac}$ covers the cells for
$\{a,c\}$ and $\{a,b,c\}$. Both boxes have the origin as a corner.
Their union volume is consequently the hypervolume indicator for the
two objective vectors $(1,1,2)$ and $(1,2,1)$, with reference point
$(0,0,0)$ and maximization.

\begin{figure}[tbp]
\centering
\includegraphics[width=\linewidth]{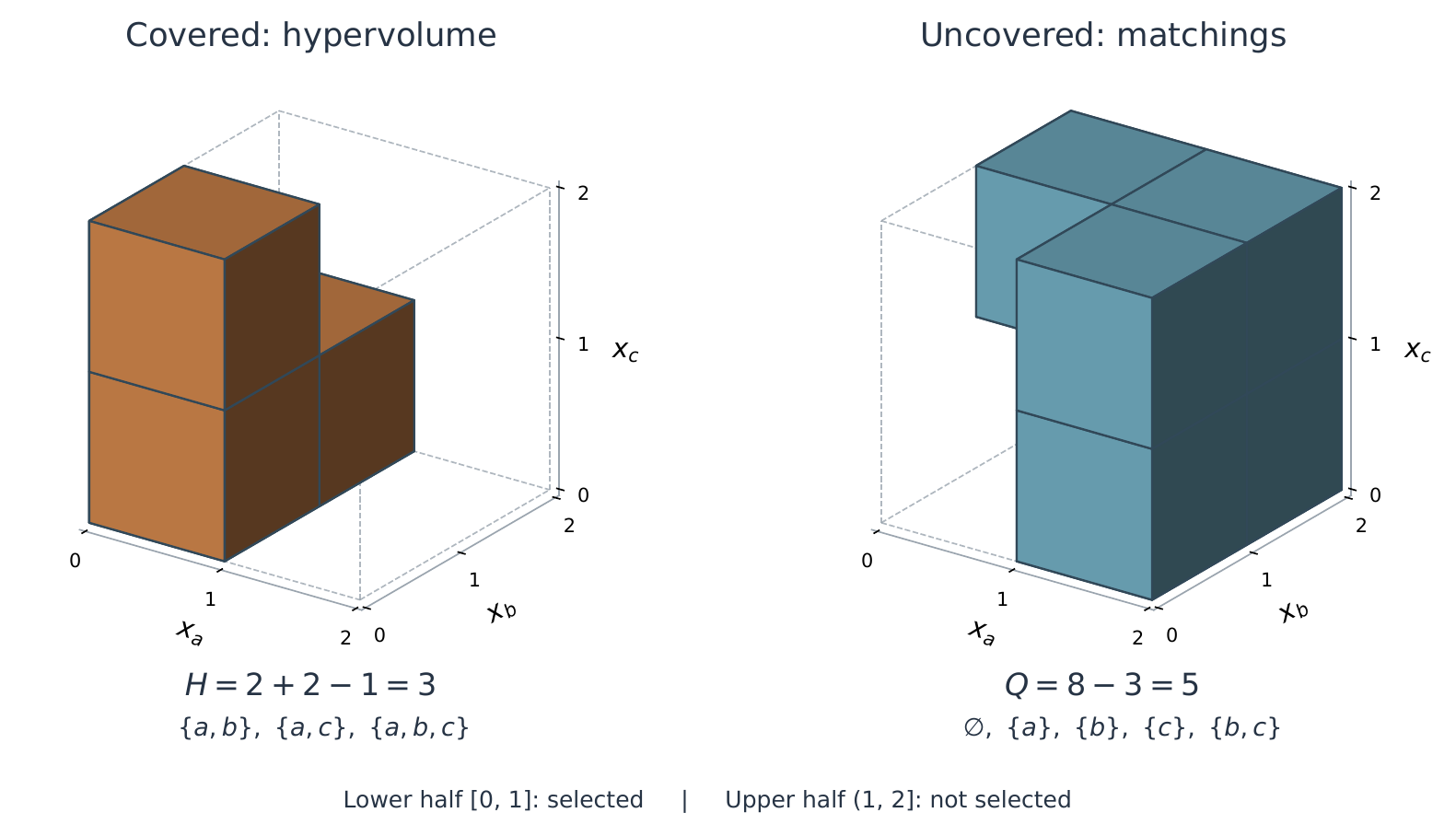}
\caption{The three-dimensional matching construction in the unit case.
The orange union consists of the three cells containing a conflicting
pair. Its complement inside the same enclosing cube consists of the
five blue cells, one for each matching. A lower coordinate interval
means that the corresponding entry is selected. The two panels use
the same axes and enclosing cube.}
\label{fig:matching-3d}
\end{figure}

Each box in \eqref{eq:3d-boxes} has volume $2$, and their intersection
is the unit cube $[0,1]^3$. Hence the covered volume is
\[
 H=2+2-1=3.
\]
The uncovered volume is $Q=8-3=5$. As shown in
Figure~\ref{fig:matching-3d}, its cells represent exactly
\[
 \varnothing,\quad \{a\},\quad \{b\},\quad \{c\},\quad \{b,c\}.
\]
These are the five matchings. Only $\{b,c\}$ is perfect, because it uses one
entry in each of the two rows and each of the two columns.

We now restore the weights and introduce a positive parameter $t$.
For an entry of weight $w$, replace the selected interval by $[0,tw]$
and the unselected interval by $(tw,1+tw]$. Their lengths are $tw$ and
$1$, respectively. The enclosing box and conflict boxes become
\[
 \begin{aligned}
 C(t)&=[0,1+ta]\times[0,1+tb]\times[0,1+tc],\\
 B_{ab}(t)&=[0,ta]\times[0,tb]\times[0,1+tc],\\
 B_{ac}(t)&=[0,ta]\times[0,1+tb]\times[0,tc].
 \end{aligned}
\]
The pattern of covered and uncovered cells is unchanged. The five
matching cells now have volumes $1$, $ta$, $tb$, $tc$, and $t^2bc$.
Writing $H(t)=\lambda_3(B_{ab}(t)\cup B_{ac}(t))$, we obtain
\begin{equation}
 \begin{aligned}
 Q(t)&=(1+ta)(1+tb)(1+tc)-H(t)\\
     &=1+t(a+b+c)+t^2bc.
 \end{aligned}
 \label{eq:3d-residual}
\end{equation}
The power of $t$ records how many entries have been selected. In
particular, the coefficient of $t^2$ is $bc=\per(A)$. Note that the
HVC oracle returns the covered volume $H(t)$. We obtain the matching
polynomial only after subtracting it from the enclosing
volume. This example explains the encoding. The lower bound will use
the same construction in a dimension that grows with the matrix size.

\subsection{The general construction}

We now keep all positions of an $r\times r$ matrix and apply the same
rule to every conflicting pair. The following notation records the
positions, their conflicts, and the resulting boxes.

Let $r\ge2$ and $E=[r]\times[r]$. We regard a matrix position
$e=(i,j)$ as an edge between row $i$ and column $j$. Distinct positions
\emph{conflict} if they share a row or a column. Let $\conf$ be the set
of unordered conflicting pairs and $\matchings$ the set of matchings,
including the empty matching.

Given positive parameters $A=(a_e)_{e\in E}$ and $t>0$, create one
coordinate for every $e\in E$. Thus the number of objectives is
$d=r^2$. For each conflicting pair $c=\{e,f\}\in\conf$, create the
corner
\begin{equation}
 p^c_g(A,t)=
 \begin{cases}
  ta_g,&g\in c,\\
  1+ta_g,&g\notin c.
 \end{cases}
 \label{eq:corners}
\end{equation}
The resulting number of corners is
\begin{equation}
 n=|\conf|=2r\binom r2=r^2(r-1).
 \label{eq:counts}
\end{equation}
No two distinct positions share both their row and their column, so
row conflicts and column conflicts do not overlap in the count.
For two distinct conflict pairs, one corresponding corner is smaller
in one coordinate and larger in another. Thus the corners form an
antichain: none is dominated by another.

Define the ambient box and the queried hypervolume by
\[
 C(A,t)=\prod_{e\in E}[0,1+ta_e],\qquad
 H_r(A,t)=\HV_{r^2}(\{p^c(A,t):c\in\conf\}).
\]

The ambient volume is a product of $r^2$ linear factors. Subtracting
$H_r$ gives the volume of the uncovered part of $C(A,t)$. The following
identity expresses this volume as a weighted sum over matchings.

\begin{theorem}[Matching polynomial as residual volume]
\label{thm:matching}
For all positive $A,t$,
\begin{equation}
 \boxed{\quad
 Q_r(A,t):=\prod_{e\in E}(1+ta_e)-H_r(A,t)
   =\sum_{M\in\matchings}t^{|M|}\prod_{e\in M}a_e.
 \quad}
 \label{eq:matching}
\end{equation}
In particular,
\begin{equation}
 \deg_t Q_r\le r,\qquad [t^r]Q_r(A,t)=\per_r(A).
 \label{eq:coefficient}
\end{equation}
\end{theorem}

\begin{proof}
Partition each coordinate interval into two disjoint pieces:
\[
 [0,1+ta_e]=[0,ta_e]\;\dot\cup\;(ta_e,1+ta_e].
\]
Call the first choice selected. For $S\subseteq E$, the corresponding
product cell has volume $t^{|S|}\prod_{e\in S}a_e$, since each unselected
interval has length one.

A point in this cell lies in the box for $c=\{e,f\}$ exactly when
$e,f\in S$. The other coordinates impose no further restriction inside
$C(A,t)$. The cell avoids the union precisely when $S$ has no conflicting
pair, which means that $S$ is a matching. Summing the volumes of these
disjoint residual cells proves \eqref{eq:matching}. A matching has at
most $r$ edges, and its size is $r$ exactly when it is a perfect
matching. These matchings correspond to permutations, giving
\eqref{eq:coefficient}.
\end{proof}

Thus a cell is covered precisely when its selected positions contain
a conflicting pair. The uncovered cells correspond to matchings.
The subtraction from the ambient volume is the step that passes from
these excluded selections to the matching polynomial. The HVC oracle
itself returns the volume of the union of anchored boxes.

\paragraph{Polynomial dependence on the parameters.}
The hypervolume function is piecewise polynomial in its corner coordinates.
Here every coordinate has two levels in a fixed order,
$ta_e<1+ta_e$, on the whole positive parameter domain.
Equation~\eqref{eq:matching} therefore identifies $H_r$ with a single
polynomial in $A,t$. In the remainder, $H_r$ denotes that
polynomial as well as its geometric evaluation on positive parameters.
For interpolation, it is useful to record the degree bounds separately:
\begin{equation}
 \deg_t H_r\le r^2,\qquad \deg_{A,t}H_r\le2r^2,
 \qquad \deg_t Q_r\le r.
 \label{eq:degrees}
\end{equation}
The small degree used for interpolation belongs to the \emph{residual}
$Q_r$, after cancellation, not to the queried hypervolume $H_r$.

\subsection{A numerical example in four dimensions}

The three-dimensional picture omitted one zero entry. To see the full
construction for a matrix with all entries positive, we next give a
$2\times2$ example and compute the volumes needed for interpolation.

Take
\[
 A=\begin{pmatrix}2&3\\5&7\end{pmatrix},\qquad
 \per(A)=2\cdot7+3\cdot5=29.
\]
There are four coordinates, four conflict boxes, and seven matchings:
the empty matching, four singleton matchings and two perfect matchings.
At $t=1$, ordering coordinates as $(11,12,21,22)$, the corners are
\[
 (2,3,6,8),\quad(3,4,5,7),\quad
 (2,4,5,8),\quad(3,3,6,7).
\]
The ambient box has upper corner $(3,4,6,8)$. The matching sum gives
\[
 Q_2(A,t)=1+17t+29t^2,\qquad
 H_2(A,t)=72t^2+247t^3+210t^4.
\]
The numbers in Table~\ref{tab:example} give
$(313-2\cdot151+47)/2=29$. This calculation illustrates the construction,
but it does not establish an asymptotic lower bound in fixed dimension four.

\begin{table}[htbp]
\centering
\caption{Exact evaluations in the $2\times2$ example.}
\label{tab:example}
\begin{tabular}{@{}rrrr@{}}
\toprule
$t$ & Ambient volume & Hypervolume $H_2(A,t)$ & Residual $Q_2(A,t)$\\
\midrule
1 & 576 & 529 & 47\\
2 & 5775 & 5624 & 151\\
3 & 24640 & 24327 & 313\\
\bottomrule
\end{tabular}
\end{table}

\section{Transferring the arithmetic lower bound}
\label{sec:transfer}

The geometric construction has produced a polynomial whose leading
coefficient is the permanent. It remains to recover that coefficient
using only polynomially many exact volume evaluations and arithmetic
operations. The next formula does this with $r+1$ positive values of
$t$. Once the formula is available, a small circuit for the constructed
hypervolume would give a small circuit for the permanent.

\begin{lemma}[Leading coefficient from positive evaluation points]
\label{lem:interpolation}
If $q(t)$ has degree at most $r$ over a field of characteristic zero,
then
\begin{equation}
 [t^r]q(t)=\sum_{j=0}^r
       \frac{(-1)^{r-j}}{j!(r-j)!}\,q(j+1).
 \label{eq:interpolation}
\end{equation}
\end{lemma}

The formula is the $r$th forward difference at $1$, divided by $r!$.
Successive differences remove all terms of degree below $r$, while the
term $t^r$ contributes $r!$. Appendix~\ref{app:interpolation} gives the
details. All query points are positive,
and the rational coefficients are permitted circuit constants. The
formula introduces no division gates. This argument is stated in
characteristic zero, where the required factorials are nonzero.

\begin{theorem}[Unconditional circuit reduction]
\label{thm:transfer}
Over $\Q$ or $\R$, the polynomial family $H_r$ defined in
Section~\ref{sec:construction} satisfies
\begin{equation}
 \boxed{\size(\per_r)\le(r+1)\size(H_r)+O(r^3).}
 \label{eq:circuit-transfer}
\end{equation}
Consequently, any superpolynomial permanent circuit lower bound transfers
to these hypervolume polynomials, with only polynomial overhead.
\end{theorem}

\begin{proof}
Use $r+1$ copies of a circuit for $H_r(A,t)$, specializing $t$ to
$1,2,\ldots,r+1$. For each value, compute
$\prod_e(1+ta_e)$ with $O(r^2)$ additional gates and subtract the
queried hypervolume. The result is $Q_r(A,t)$. Apply
\eqref{eq:interpolation}. The extra work is $O(r^3)$ in total, and
Theorem~\ref{thm:matching} identifies the output with $\per_r(A)$.
The geometric identity for positive inputs is a polynomial identity,
so the resulting circuit computes the formal permanent.
\end{proof}

Note that Theorem~\ref{thm:transfer} assumes no complexity-class
separation. It describes how to compute one polynomial from another.
The assumption $\VP_{\R}\ne\VNP_{\R}$ enters only in the following
lower-bound consequence.

\begin{corollary}[Conditional circuit lower bound for HVC]
\label{cor:hv-lower}
If $\VP_{\R}\ne\VNP_{\R}$, the family $(H_r)$ does not have
polynomially bounded arithmetic circuit size. Equivalently,
\[
 (H_r)\notin\VP_{\R}.
\]
The obstruction is to a polynomial bound in the growing parameters
$d=r^2$, $n=r^2(r-1)$, or the dense coordinate count $nd$.
\end{corollary}

\begin{proof}
If $\size(H_r)$ were polynomially bounded in $r$,
\eqref{eq:circuit-transfer} would give polynomial-size circuits for
the permanent. Its $\VNP$-completeness over $\R$
\cite[Theorem 2]{ValiantAlgebra} would then imply
$\VP_{\R}=\VNP_{\R}$, contrary to the hypothesis.
The parameters $r,d,n,nd$ are polynomially related along this family.
\end{proof}

\begin{corollary}[Conditional lower bound for the KMP]
\label{cor:klee}
If $\VP_{\R}\ne\VNP_{\R}$, no polynomial-size arithmetic-circuit
family solves the KMP exactly on all instances of the form
\eqref{eq:corners}. Consequently no exact arithmetic/comparison
algorithm with the operations covered in Appendix~\ref{app:branches}
has running time polynomial in both the number of boxes and the
dimension on all inputs.
\end{corollary}

Every algorithm for the general KMP must handle these anchored
instances, whose lower corners are zero. This conclusion does not
assert identical optimal dimension dependence for the KMP and HVC.
The class-separation assumption alone gives
no particular numerical superpolynomial rate. We consider a stronger
quantitative premise only in the discussion.

\paragraph{General position and completeness.}
Appendix~\ref{app:general-position} removes same-axis coordinate ties
with polynomially many evaluations. Appendix~\ref{app:vnp} proves that
$(H_r)$ is itself $\VNP$-complete under c-reductions in characteristic
zero.

\section{Ordinary \texorpdfstring{$\ell_1$}{l1} magnitude}
\label{sec:magnitude}

We turn next to a related measure of the dominated region. Ordinary
$\ell_1$ magnitude includes contributions from lower-dimensional
projections as well as the full-dimensional volume. At first this
suggests many separate volume computations. The aim of this section
is to show that, for the anchored unions considered here, a simple
change of upper corners combines those contributions into one
HVC oracle call. This also allows the permanent reduction to
be carried over to magnitude.

Equip $D(P)$ with the distance
$d_1(x,y)=\sum_i|x_i-y_i|$. Magnitude uses the similarity kernel
$k(x,y)=e^{-d_1(x,y)}$. For a finite set $X=\{x_1,\ldots,x_m\}$,
let $Z_{ij}=k(x_i,x_j)$. Its magnitude is then
\[
 \Mag(X)=\one^{\mathsf T}Z^{-1}\one.
\]
This kernel is strictly positive definite on distinct points of
$\R^d$. For compact sets, magnitude is the supremum over finite
subsets. The definition measures metric size, not the number of
objective vectors in $P$.

For finite unions of anchored boxes, the projection formula is
\cite[Theorem 3.3]{Emmerich2026Magnitude}
\begin{equation}
 \boxed{\Mag(D(P))=
 \sum_{S\subseteq[d]}2^{-|S|}\lambda_{|S|}(\pi_S D(P))
 =\mu_d(D(P)),}
 \label{eq:magnitude}
\end{equation}
where
\begin{equation}
 \mu_d=\bigotimes_{i=1}^d\left(\delta_0+\frac12\lambda\right).
 \label{eq:product-measure}
\end{equation}
For nonempty $D(P)$ the empty-subset term in \eqref{eq:magnitude} is one.
The empty set has magnitude zero. Appendix~\ref{app:magnitude}
gives a direct proof from the kernel, including the case of zero-length
box sides.

\subsection{The product measure and its projection terms}

The product measure in \eqref{eq:product-measure} explains why
lower-dimensional projection volumes appear in magnitude.
The measure $\delta_0$ assigns mass one to the point $0$ and zero to
sets not containing $0$. For example,
\[
 (\delta_0+\lambda/2)([0,a])=1+a/2.
\]
In the product expansion of \eqref{eq:product-measure}, choose the
Lebesgue term in coordinates $S$ and the Dirac term outside $S$.
Integration then fixes every coordinate outside $S$ to zero. The relevant
slice is
\begin{equation}
 \{x_S:(x_S,0_{-S})\in D(P)\}=\pi_S D(P).
 \label{eq:slice}
\end{equation}
Indeed, every point in that slice is in the projection. Conversely, if
$x_S$ occurs in the projection, then $(x_S,y_{-S})\in D(P)$ for some
nonnegative $y_{-S}$. Downward closure permits replacing $y_{-S}$ by
zero. This proves \eqref{eq:slice} and explains every term of the sum.

The positive product measure $\mu_d$ therefore provides a way to
evaluate magnitude on these downsets. Its restriction to $D(P)$ is generally \emph{not} the
weighting measure whose kernel potential is one. For an interval, that
weighting measure is $(\delta_0+\delta_a+\lambda|_{[0,a]})/2$.
It has the same total mass as the restriction of $\mu_1$, but the two
measures distribute that mass differently.

\subsection{A conversion requiring one HVC oracle call}

Transforming the upper corners combines all projection terms into a
single hypervolume evaluation. The following identity gives this
conversion exactly.

\begin{proposition}[Magnitude as transformed hypervolume]
\label{prop:mag-hv}
For a finite set $P\subseteq\R_{\ge0}^d$,
\begin{equation}
 \boxed{\Mag(D(P))=
 \HV_d\bigl(\{\one+p/2:p\in P\}\bigr).}
 \label{eq:mag-hv}
\end{equation}
The reference point on the right is still zero. Only the upper corners
are transformed.
\end{proposition}

\begin{proof}
For one coordinate define $T(y)=2\max\{y-1,0\}$ on $[0,\infty)$.
The unit interval collapses to zero, contributing a unit atom, and the
remaining half-line is stretched by two. Thus the pushforward of
Lebesgue measure under $T$ is $\delta_0+\lambda/2$. Coordinatewise,
\[
 T^{-1}(D(P))=\bigcup_{p\in P}\prod_i[0,1+p_i/2].
\]
Taking volumes and using \eqref{eq:magnitude} proves the identity.
\end{proof}

There is also a reverse exact evaluation reduction with $O(nd)$
arithmetic operations and comparisons. For HVC, first discard
boxes with a zero side. If any boxes remain, set
$b_i=\min_{p\in P}p_i>0$, $s_i=2/b_i$, and
$p'_i=2(s_i p_i-1)$. All $p'_i\ge2$, and
\begin{equation}
 \Mag(D(P'))=\left(\prod_i s_i\right)\HV_d(P).
 \label{eq:reverse}
\end{equation}
If no boxes remain, the hypervolume is zero. Formula~\eqref{eq:reverse}
follows by applying \eqref{eq:mag-hv} and rescaling coordinates.
It is an evaluation reduction, not a global arithmetic projection in
symbolic coordinates, because selecting the $b_i$ uses minima.

These conversions relate exact magnitude computation on the dominated
sets to HVC without explicitly computing all $2^d$ projected volumes. This does not make either problem
uniformly polynomial in the number of objectives.

\subsection{A direct arithmetic reduction for magnitude}

To transfer the permanent lower bound directly to magnitude, we use a
fixed rescaling of the conflict boxes. This avoids the input-dependent
scaling above and keeps the coordinates polynomial in $A,t$.
Keep the conflict pairs from Section~\ref{sec:construction}, but use
the low and high coordinate values
\[
 \ell_e=2ta_e,\qquad L_e=2ta_e+2.
\]
Let $D^{\mathrm{mag}}_r(A,t)$ be the union of the conflict boxes with
these levels and put $G_r(A,t)=\Mag(D^{\mathrm{mag}}_r(A,t))$.

\begin{proposition}[Permanent as a magnitude residual coefficient]
\label{prop:mag-reduction}
For positive $A,t$,
\begin{align}
 R_r(A,t)
 &:=\prod_{e\in E}(2+ta_e)-G_r(A,t)\notag\\
 &=\sum_{M\in\matchings}\prod_{e\in M}(1+ta_e),
 \label{eq:mag-residual}\\
 [t^r]R_r(A,t)&=\per_r(A),\qquad \deg_t R_r\le r.
 \label{eq:mag-coefficient}
\end{align}
Hence
\begin{equation}
 \size(\per_r)\le(r+1)\size(G_r)+O(r^3).
 \label{eq:mag-transfer}
\end{equation}
If $\VP_{\R}\ne\VNP_{\R}$, the family $(G_r)$ has no
polynomially bounded arithmetic circuit size.
\end{proposition}

\begin{proof}
Under $\delta_0+\lambda/2$, the disjoint intervals
$[0,\ell_e]$ and $(\ell_e,L_e]$ have masses $1+ta_e$ and $1$.
The atom at zero is included only in the first piece. The selected
coordinates of a point in the residual again form exactly a matching.
Multiplying masses proves \eqref{eq:mag-residual}. Only perfect matchings
contribute to its coefficient of degree $r$. Apply the same interpolation
as in Theorem~\ref{thm:transfer}.
\end{proof}

Here $R_r$ is the \emph{product-measure mass} of the residual. It is not
asserted to be the intrinsic magnitude of that residual, which need not
be downward closed. Also $R_r\ne Q_r$: in the earlier numerical example,
$R_2(A,t)=7+34t+29t^2$, whereas $Q_2(A,t)=1+17t+29t^2$.
Their common leading coefficient is the permanent.

\section{Consequences for symbolic representations}
\label{sec:primitives}

A symbolic method may describe a volume by a short list of objects
rather than immediately evaluating a number. Does a short description
also give an efficient exact computation? To answer this question, we
must account for the work needed to construct the objects and to
evaluate them. The following bounds make those costs explicit.

Suppose a symbolic scheme evaluates $H_r$ exactly on the constructed
positive parameter domain. Let $B(r)$ bound its construction cost in
arithmetic gates, let $S(r)$ bound the number of final primitives, and
let $E(r)\ge1$ bound the arithmetic cost of evaluating each primitive
from the prepared state. We require these to be uniform worst-case
bounds over the parameter domain. Assume that assembling the resulting
values costs $O(S)$.
When all these steps admit the stated circuit simulation,
\begin{equation}
 \size(H_r)\le B(r)+O(S(r)E(r)).
 \label{eq:primitive-upper}
\end{equation}
The same assertion holds for $G_r$. Thus, conditional on
$\VP_{\R}\ne\VNP_{\R}$,
\begin{equation}
 \boxed{B(r)+S(r)E(r)\text{ is not polynomially bounded in }r.}
 \label{eq:primitive-lower}
\end{equation}
If both $B$ and $E$ are polynomially bounded, $S$ must be
superpolynomial in the worst case. This does not force every individual
input to require many primitives. Without these hypotheses,
construction or evaluation may account for the computational cost even
when the final representation is small. A single object storing an
unevaluated integral or an oracle for a hard polynomial is not a
constant-cost arithmetic primitive.

\paragraph{Arithmetic comparison algorithms.}
A uniformly bounded arithmetic algorithm using addition, subtraction,
multiplication and comparisons on positive real inputs has a branch
valid on an open region. Freezing that branch produces a polynomial
circuit. Since its output agrees with $H_r$ there, it agrees identically.
Appendix~\ref{app:branches} proves this statement and extends it to
division by eliminating division gates with polynomial overhead in the
output degree. Thus comparisons and divisions do not avoid the stated
superpolynomial obstruction. For counts of rational operations, this
simulation inserts a polynomial factor into
\eqref{eq:primitive-upper}, which does not change
\eqref{eq:primitive-lower}. Operations such as bit packing and integer
rounding require a different simulation and are outside this argument.

\section{Exact algorithms and approximation}
\label{sec:limits}

The \hyperref[sec:related]{related-work section} describes known
algorithms and lower bounds. We now examine what our arithmetic
reduction implies for these settings. Two distinctions are especially
relevant: whether the dimension is fixed, and whether the answer must
be exact. We discuss these in turn, since the construction treats
growing dimension and exact evaluation together.

\subsection{Exact algorithms and fixed dimension}

A comparison with exact algorithms separates the costs of growing and
fixed dimension. Inclusion--exclusion gives an elementary bound when
the dimension is allowed to vary:
\begin{equation}
 \HV_d(P)=\sum_{\varnothing\ne I\subseteq[n]}
 (-1)^{|I|+1}\prod_{k=1}^d\min_{i\in I}p^i_k.
 \label{eq:ie}
\end{equation}
Computing each subset's coordinatewise minimum from a smaller subset
gives $O(d2^n)$ arithmetic/comparison operations, after the input is
read. For rational coordinates, a bit-complexity analysis must also
account for the cost of each exact number operation.

For fixed $d$, the algorithms summarized in the
\hyperref[sec:related]{related-work section} have polynomial running
time in $n$. In particular, Table~\ref{tab:hvc-bounds} gives the HVC
bounds. These statements allow dimension-dependent constants and do
not specify a complete uniform dependence on $d$.

The constructed lower-bound family has $d=r^2\to\infty$. Its scope
therefore has three further limitations.
\begin{itemize}
 \item It does not establish an $n^{4/3}$ lower bound in four dimensions
 or prove that Chan's exponent is optimal.
 \item It does not establish a lower bound that is exponential in $d$
 or one of the form $n^{\Omega(d)}$.
 \item It does not exclude every algorithm with running time $f(d)n^C$
 when $f$ is an arbitrary function of the dimension.
\end{itemize}
The parameterized results of Bringmann and of Bringmann and
Friedrich supply separate obstructions to the last two types of
running time under ETH or $\mathrm{FPT}\ne\mathrm{W[1]}$
\cite{Bringmann2013,BringmannFriedrich2013}. Those assumptions are
distinct from $\VP_{\R}\ne\VNP_{\R}$, and their conclusions do not
follow from our circuit reduction alone.

On a fixed coordinate-order
region and in fixed dimension, a coordinate grid has only $O((n+1)^d)$
cells. Summing the volumes of its covered cells therefore gives a
polynomial-size arithmetic expression. The lower bound here is compatible with that
fact.

\subsection{Randomized relative-error approximation}

Randomized approximation offers a different route when an exact value
is unnecessary. The guarantees below depend on the input
representation and on whether the dimension is fixed.

A relative-error approximation seeks $\widehat V$ with
$\Pr[|\widehat V-V|\le\varepsilon V]\ge1-\delta$.
The algorithms of Bringmann and Friedrich and of Bringmann et al.,
reviewed in the \hyperref[sec:related]{related-work section}, provide
such estimates in their respective models
\cite{BringmannFriedrich,BringmannEtAl2025}. Repeating an algorithm
independently and taking the median increases the success probability,
with a logarithmic factor in $1/\delta$.

To understand why these approximation algorithms do not conflict with
our lower bound, note that the reduction uses exact values. Forming the
residual volume subtracts the covered volume from the ambient volume.
Both quantities may be large compared with their difference. Moreover,
coefficient extraction uses signed combinations of the residual values.
A small relative error in the covered volume need not give a useful
relative error in the residual or its leading coefficient. Thus the
exact reduction does not preserve relative-error guarantees.

\section{Discussion and conclusions}
\label{sec:discussion}

We close by separating the unconditional reduction from the conditional
lower bounds. We then assess the quantitative consequences of the
announced result and the scope of our conclusions for practical
optimization settings.

The result announced by Claude AI (Anthropic) in
\emph{VP $\ne$ VNP over every field} on 23 November 2026 remains in
preprint status \cite{Claude2026}. The lower-bound corollaries above
assume $\VP_{\R}\ne\VNP_{\R}$ and therefore depend on a valid proof of
that separation. The reductions and exact identities proved here are
unconditional, and they remain valid regardless of the status or
correctness of that preprint.

That preprint also states the stronger quantitative premise
\begingroup
\renewcommand*{\theHequation}{announced-permanent}
\begin{equation}
 \size_{\R}(\per_r)>
 r^{c(\log_2 r)^{1/3}}=2^{c(\log_2 r)^{4/3}}
 \quad\text{for all sufficiently large }r,
 \tag{A}\label{eq:announced}
\end{equation}
\endgroup
for some $c>0$ \cite{Claude2026}. Assuming this
specific premise, \eqref{eq:circuit-transfer} and
\eqref{eq:mag-transfer} yield
\begin{equation}
 \size_{\R}(H_r),\ \size_{\R}(G_r)
 \ge 2^{\Omega((\log r)^{4/3})}.
 \label{eq:hv-lower}
\end{equation}
Indeed, subtracting $O(r^3)$ and dividing by $r+1$ in the transfer
inequality preserves that rate. This numerical rate does \emph{not}
follow from $\VP_{\R}\ne\VNP_{\R}$ alone. The preprint also discusses
approximate arithmetic circuits, but its notion of approximation differs
from the randomized relative-error volume estimates discussed in
Section~\ref{sec:limits} \cite{Claude2026}.

Our contribution therefore complements the existing lower bounds.
It supplies an unconditional reduction for the formal hypervolume
polynomials and a conditional arithmetic-circuit consequence.
It does not improve the fixed-dimensional exponents in
Table~\ref{tab:kmp-exponents}, and the counting and parameterized
results retain their separate roles. The class separation alone
also does not establish an explicit exponential circuit bound or
resolve $\mathrm P$ versus $\mathrm{NP}$.

For multiobjective optimization, the lower-bound result is primarily
of theoretical value. HVC is normally performed
for a fixed number of objectives, while the number of objective
vectors may vary. In the constructed family, however, the number of
objectives is $d=r^2$ and grows with the matrix order. The result
therefore explains a limitation of exact computation when both
parameters are allowed to grow, but it gives no lower-bound conclusion
for a fixed number of objectives. Improving exact
algorithms in small fixed dimensions remains a separate and
practically relevant problem.

\section*{Tool and computational resource disclosure}

Following the disclosure recommendation of the
\href{https://leidendeclaration.ai/}{Leiden Declaration on Artificial
Intelligence and Mathematics}, the author describes the machine-assistance
used in preparing this paper. OpenAI Codex Astra supported proof checking
and text integration. Writely and Lumo AI (Proton) provided language and
other support. Machine-assistance also contributed to proof refinement
and preparation of the example figure. The author developed the
mathematical derivations, the text, and the proofs, and
retains responsibility for the correctness of the arguments and results
and for the final manuscript.

\appendix
\section{The coefficient-extraction identity}
\label{app:interpolation}

The interpolation formula used in Section~\ref{sec:transfer} follows
from finite differences. The calculation also explains why its
coefficients are permitted rational circuit constants.

Let $\Delta q(t)=q(t+1)-q(t)$. If $q$ has degree $k\ge1$ and leading
coefficient $a_k$, then $\Delta q$ has degree $k-1$ and leading
coefficient $ka_k$. Repeating this operation $r$ times eliminates every
monomial of degree less than $r$ and sends $t^r$ to $r!$. Thus
\[
 \Delta^r q(1)=r![t^r]q(t).
\]
Expanding the repeated difference gives
\[
 \Delta^r q(1)=\sum_{j=0}^r(-1)^{r-j}\binom rj q(1+j).
\]
Division by $r!$ yields Lemma~\ref{lem:interpolation}. The fractions
are fixed rational constants, depending only on $r$. This distinction
matters: multiplying by a constant such as $1/r!$ is allowed in a
division-free circuit over $\Q$ or $\R$.

For positive rational matrix entries and the integer query points used here,
the coordinates also have polynomial encoding length. The construction
therefore provides a polynomial-time exact numerical oracle reduction
in the bit model as well. That fact alone does not transfer an
arithmetic circuit lower bound to arbitrary bit algorithms.

\section{Removing coordinate ties exactly}
\label{app:general-position}

We show how to remove coordinate ties while preserving the exact
reduction.
Coordinate general position means that, on each axis, different upper
corners have different coordinate values. The unperturbed construction
has two levels on each axis, so it does not satisfy that condition.

Enumerate the $n$ conflict boxes as $c=1,\ldots,n$ and set
\begin{equation}
 p^c_g(A,t,\eta)=p^c_g(A,t)+\eta\frac{c}{n+1},
 \qquad 0<\eta<1.
 \label{eq:perturbation}
\end{equation}
Within each level the coordinates are now distinct. A low coordinate
is still strictly less than every high coordinate on the same axis,
because the original gap is one and the perturbation difference has
absolute value less than one. Positivity and the antichain property
are preserved. The ordering depends only on the low/high pattern and
the index $c$, not on $A,t,\eta$ in this domain.

Let $H_r^\eta(A,t)$ be the perturbed hypervolume. Apply
\eqref{eq:ie}. Since the coordinate ordering is fixed, each
coordinatewise minimum is a fixed affine expression in $\eta$. A product has at most
$d$ such factors, so the whole result is a polynomial in $\eta$ of
degree at most $d=r^2$. It is also a polynomial in the other parameters.
Its value at $\eta=0$ is the original $H_r(A,t)$.

Choose $d+1$ distinct constants in $(0,1)$, for example
$\eta_k=k/(d+2)$, $k=1,\ldots,d+1$. Lagrange interpolation gives
\begin{equation}
 H_r(A,t)=\sum_{k=1}^{d+1}\gamma_k H_r^{\eta_k}(A,t),
 \qquad
 \gamma_k=\prod_{\substack{1\le h\le d+1\\h\ne k}}
             \frac{-\eta_h}{\eta_k-\eta_h}.
 \label{eq:eta-interpolation}
\end{equation}
The constants $\gamma_k$ are rational and independent of $A,t$.

For each $t=1,\ldots,r+1$, first recover the unperturbed $H_r(A,t)$
using \eqref{eq:eta-interpolation}, then form $Q_r(A,t)$, and only then
apply Lemma~\ref{lem:interpolation} in $t$. This uses
$(r+1)(d+1)=O(r^3)$ geometric queries and polynomial extra work. Hence
the circuit and arithmetic/comparison lower bounds survive coordinate
general position with polynomial overhead.

\paragraph{Order of coefficient extraction.}
The perturbed boxes can extend beyond the original ambient box
$C(A,t)$. Moreover,
$\prod_e(1+ta_e)-H_r^\eta(A,t)$ need not have degree at most $r$ in
$t$. It cannot be given the original matching-residual interpretation.
We must first recover the value at $\eta=0$ before using the
degree-$r$ cancellation.
The same perturbation argument applies to the magnitude family by
Proposition~\ref{prop:mag-hv}. The gap between its low and high coordinate
values is two before the corner transformation.

\section{A formal \texorpdfstring{$\VNP$}{VNP} classification}
\label{app:vnp}

We prove membership without treating a geometric integration operation
as an arithmetic gate. For $z\in\{0,1\}^{E}$ define the polynomials
\begin{align*}
 w(z,A,t)&=\prod_{e\in E}(1-z_e+z_e ta_e),\\
 b(z)&=1-\prod_{\{e,f\}\in\conf}(1-z_ez_f).
\end{align*}
On Boolean $z$, $b(z)$ is one if the selected positions contain a
conflict, and zero otherwise. The value of $w$ is the volume of the
corresponding cell. Therefore
\begin{equation}
 H_r(A,t)=\sum_{z\in\{0,1\}^{r^2}}w(z,A,t)b(z).
 \label{eq:vnp-witness}
\end{equation}
The summand has an $O(r^3)$-size circuit, a polynomial number of
variables, and polynomial degree, so it is a $\VP$ family. This is
exactly a $\VNP$ witness for $H_r$.

Theorem~\ref{thm:transfer} gives an arithmetic oracle reduction from
the permanent to $H_r$. Combining it with Valiant's permanent
completeness theorem \cite{ValiantAlgebra} shows that $(H_r)$ is
$\VNP$-complete under c-reductions over characteristic zero. The
interpolation step is why the stated reduction notion is c-reduction,
not projection.

This classification concerns the explicit polynomial family $H_r$.
It does not put the unrestricted, globally piecewise-polynomial
hypervolume map into a class whose objects are single polynomials.

\section{A direct proof of the magnitude formula}
\label{app:magnitude}

This appendix proves \eqref{eq:magnitude} from the similarity kernel
rather than assuming additivity of magnitude for arbitrary unions.
All sets here are compact finite unions of anchored boxes.

\subsection{Interval and box weighting measures}

The proof begins with weighting measures for intervals. Their products
will give the corresponding measures for boxes.

For $a\ge0$ define the finite measure
\[
 w_a=\tfrac12\delta_0+\tfrac12\delta_a
                   +\tfrac12\lambda|_{[0,a]}.
\]
When $a=0$ the half-atoms combine into $\delta_0$. Direct integration,
separating $0\le x\le a$ and $x\ge a$, gives
\begin{equation}
 \int e^{-|x-y|}\,dw_a(y)=e^{-(x-a)_+},\qquad x\ge0,
 \label{eq:interval-potential}
\end{equation}
where $u_+=\max\{u,0\}$. In particular the potential is one on
$[0,a]$, and the total mass is $1+a/2$.

For a box $[0,p]$, set $w_p=\bigotimes_iw_{p_i}$. The factorization
$e^{-\|x-y\|_1}=\prod_i e^{-|x_i-y_i|}$ implies
\begin{equation}
 \int e^{-\|x-y\|_1}\,dw_p(y)
       =\exp\!\left(-\sum_i(x_i-p_i)_+\right),
 \label{eq:box-potential}
\end{equation}
and $w_p([0,p])=\prod_i(1+p_i/2)$.

\subsection{A weighting measure for an anchored union}

Inclusion--exclusion combines the box measures into a signed measure
supported on the anchored union. We check that its potential equals
one throughout the union.

Let $P=\{p^1,\ldots,p^n\}$ be nonempty. For nonempty
$I\subseteq[n]$, write $p^I=\bigwedge_{i\in I}p^i$ for the coordinatewise
minimum. The intersection of the corresponding anchored boxes is
$[0,p^I]$. Define the finite signed measure
\begin{equation}
 w_D=\sum_{\varnothing\ne I\subseteq[n]}(-1)^{|I|+1}w_{p^I}.
 \label{eq:union-weight}
\end{equation}
Its support lies in $D=D(P)$.

Fix $x\in D$ and choose $j$ such that $x\le p^j$. Pair every nonempty
$I\subseteq[n]\setminus\{j\}$ with $I\cup\{j\}$. Their potentials
from \eqref{eq:box-potential} agree, since for each coordinate $k$,
\[
 (x_k-\min\{p^I_k,p^j_k\})_+=(x_k-p^I_k)_+.
\]
The signs of the two terms are opposite. All paired terms cancel,
and the remaining singleton $\{j\}$ has potential one. Hence
\begin{equation}
 \int_D e^{-\|x-y\|_1}\,dw_D(y)=1\qquad(x\in D).
 \label{eq:potential-one}
\end{equation}

\subsection{Identification of magnitude from the potential}

A constant potential identifies the total mass of this measure with
magnitude. The energy argument below connects that fact to the
definition through finite subsets.

For finite signed measures on $D$, define the energy
\[
 \mathcal E(\nu,\rho)=\iint_D e^{-\|x-y\|_1}\,d\nu(x)\,d\rho(y).
\]
Positivity of this bilinear form follows, for example, by taking
products of the elementary Fourier identity
\[
 e^{-|u-v|}=\frac1\pi\int_{\R}
                  \frac{e^{i\xi(u-v)}}{1+\xi^2}\,d\xi.
\]
For finitely supported nonzero measures on distinct points, the energy
is strictly positive, so we can apply the Cauchy--Schwarz inequality.
Equation~\eqref{eq:potential-one} gives
\[
 \mathcal E(\nu,w_D)=\nu(D),\qquad
 \mathcal E(w_D,w_D)=w_D(D).
\]
Consequently, every nonzero finitely supported signed measure $\nu$ satisfies
\begin{equation}
 \frac{\nu(D)^2}{\mathcal E(\nu,\nu)}\le w_D(D).
 \label{eq:energy-bound}
\end{equation}
For a finite support $X$ with similarity matrix $Z$, maximizing the
left side over its weight vectors gives
$\one^{\mathsf T}Z^{-1}\one$ by Cauchy--Schwarz in the inner product
defined by $Z$. Its supremum over finite supports is therefore the
definition of $\Mag(D)$.

For the reverse inequality, partition compact $D$ into sets of diameter
tending to zero, and move the signed mass of each cell to a
representative in that cell. The resulting finitely supported measures
$\nu_m$ have the same total mass as $w_D$, uniformly bounded total
variation, and energies converging to $\mathcal E(w_D,w_D)$ by uniform
continuity of the kernel. Moreover $w_D(D)>0$: this follows directly
from the inclusion--exclusion mass computation in the next paragraph,
since $D$ contains the origin and $\mu_d$ has a unit atom there. Taking
limits in the variational quotient proves $\Mag(D)=w_D(D)$.

\subsection{Computing the mass and the projection terms}

It remains to evaluate the mass just identified with magnitude.
Expanding the product measure recovers the projection-volume formula.

The total mass of \eqref{eq:union-weight} is
\begin{align*}
 w_D(D)
 &=\sum_{\varnothing\ne I\subseteq[n]}(-1)^{|I|+1}
                \prod_k(1+p^I_k/2)\\
 &=\sum_{\varnothing\ne I\subseteq[n]}(-1)^{|I|+1}
                \mu_d([0,p^I])
 =\mu_d(D).
\end{align*}
The final equality is inclusion--exclusion for the positive measure
$\mu_d$, not an assumption about magnitude. Expanding its product
and using the slice equality \eqref{eq:slice} gives the projection sum
in \eqref{eq:magnitude}. The empty union has zero measure and magnitude
by definition. This completes the proof, including degenerate boxes.

\section{When an arithmetic comparison algorithm yields a circuit}
\label{app:branches}

We justify the circuit simulation used for deterministic exact
arithmetic algorithms with comparisons. The argument first isolates
a branch on an open real domain, then incorporates division with
polynomial overhead.

\begin{lemma}[An open branch]
\label{lem:branch}
Let $U\subseteq\R^k$ be nonempty and open. Suppose a deterministic
algorithm is correct on all of $U$, uses real constants and only
addition, subtraction, multiplication and comparisons, and has a
uniform bound $T$ on the number of operations there. If its output is
a polynomial $f$ on $U$, then $f$ has an arithmetic circuit with
$O(T+k)$ gates.
\end{lemma}

\begin{proof}
For fixed input length the depth bound gives finitely many possible
execution branches. Along any one branch all computed quantities are
polynomials in the input. Gather the finitely many polynomials compared
on all branches, after subtracting the two sides of each comparison.
Discard the identically zero polynomials. The union of the zero sets of
the remaining polynomials has empty interior, so there is a point of
$U$ outside this union. In a sufficiently small neighborhood of this
point all their signs stay fixed. Identically zero comparisons also
have fixed outcomes. The algorithm therefore follows a single branch
throughout that neighborhood.

Freeze that branch and retain its arithmetic operations, replacing
subtraction by addition and multiplication by $-1$ as needed. Its output
is a polynomial $g$ computed with $O(T+k)$ gates. Correctness gives
$g=f$ on a nonempty open set, hence as a polynomial identity.
\end{proof}

To apply the lemma to a general HVC algorithm, run the algorithm on
the inputs defined by \eqref{eq:corners}. These coordinates are polynomial
expressions in the $r^2+1$ positive parameters, so the lemma applies
on that parameter domain. If the algorithm is only promised coordinate
general position, use \eqref{eq:perturbation} and the interpolation in
Appendix~\ref{app:general-position}. Polynomial input-construction
overhead does not change the superpolynomial consequence.

This is a worst-case, nonuniform circuit argument. The branch that
is valid on an open region need not be found efficiently. It covers arbitrary real constants and
sharing of computed values. It does not automatically cover algorithms
whose non-arithmetic operations have not been simulated, nor algorithms
required to work only on a finite Boolean input set.

\subsection{Allowing division with polynomial overhead}

We extend the branch argument to division by replacing rational
intermediate expressions with truncated power series.

Suppose division is also permitted, with denominators nonzero whenever
the relevant operation is executed, and the output polynomial $f$ has
degree at most $D$. The open-branch argument still applies: along a
branch all quantities are rational functions, and one avoids the zero
sets of their nonzero numerators and denominators. Freeze a branch
valid on an open region, and choose a point $a$ in that region where all
executed divisions are defined. The resulting rational expression agrees
with $f$ on an open set and hence as a rational-function identity.

Substitute $X=a+s(Y-a)$, where $s$ is a new formal parameter. Compute
the coefficients through degree $D$ in $s$ at every gate. Addition and
truncated multiplication use respectively $O(D+1)$ and $O((D+1)^2)$
arithmetic gates. At a division gate, the denominator has series
$u(s)=u_0+u_1s+\cdots$ with $u_0\ne0$, since its value at $a$ is
nonzero. Its inverse coefficients are obtained from
\[
 v_0=u_0^{-1},\qquad
 v_k=-u_0^{-1}\sum_{i=1}^k u_i v_{k-i}\quad(1\le k\le D).
\]
Here $u_0^{-1}$ is a fixed field constant, so no variable division is
used. Multiplication by this inverse implements the division gate
modulo $s^{D+1}$ with $O((D+1)^2)$ gates.

The output is the truncated series of $f(a+s(Y-a))$. This polynomial
has degree at most $D$ in $s$, so truncation loses nothing at the output.
Adding its coefficient polynomials, which is evaluation at $s=1$,
recovers $f(Y)$. The entire division-free circuit has size
$O((T+k)(D+1)^2)$. No bound on intermediate rational-function degrees
is required. For $H_r$ and $G_r$ we can take $D\le2r^2$, so this
overhead is polynomial in $r$ and preserves the transferred
superpolynomial lower bound for exact arithmetic/comparison algorithms
that also use division.

\end{document}